\documentclass[aps,prl,twocolumn,superscriptaddress,nobibnotes]{revtex4-2}
\usepackage{amssymb}
\usepackage{booktabs}
\usepackage{physics}
\usepackage{graphicx}
\usepackage{hyperref}
\usepackage{amsmath}
\usepackage{amsthm}
\usepackage{amsfonts}
\usepackage[T1]{fontenc}
\usepackage{tikz}
\usepackage{array}
\usepackage{multirow}
\usepackage{color}
\usepackage{esint}
\usepackage{bm}
\definecolor{LinkColor}{rgb}{0.75,0.0,0.2}
\usepackage{bbm}
\usepackage[english]{babel}
\usepackage{hyperref}
\hypersetup{
	pdfauthor={good guys},
	pdftitle={good title},
	colorlinks=true,
	citecolor=LinkColor,
	linkcolor=LinkColor,
	urlcolor=LinkColor,
}

\usepackage[normalem]{ulem}
\definecolor{revgray}{gray}{0.55}

\definecolor{revpurple}{rgb}{0.50,0.00,0.65}

\begin{document}
\title{Pretrained Neural Generation of Quantum Circuits for Many-Body Dynamics}

\author{Hui Yu}
\affiliation{Beijing National Laboratory for Condensed Matter Physics and Institute of Physics, Chinese Academy of Sciences, Beijing 100190, China}

\author{Jiangping Hu}
\email{jphu@iphy.ac.cn}
\affiliation{Beijing National Laboratory for Condensed Matter Physics and Institute of Physics, Chinese Academy of Sciences, Beijing 100190, China}
\affiliation{New Cornerstone Science Laboratory, Institute of Physics, Chinese Academy of Sciences, Beijing 100190, China}

\author{Shi-Xin Zhang}
\email{shixinzhang@iphy.ac.cn}

\affiliation{Beijing National Laboratory for Condensed Matter Physics and Institute of Physics, Chinese Academy of Sciences, Beijing 100190, China}

\date{\today}

\begin{abstract}
\noindent
Conventional quantum-circuit approaches to simulating quantum many-body dynamics typically require constructing or optimizing a separate circuit for each Hamiltonian and target evolution time, making repeated simulations computationally expensive. Here we alleviate this cost with a neural generator that is trained once and can then generate a circuit without further optimization for any unseen Hamiltonian, from any initial state, at any evolution time from training ensembles, and transfers to different system sizes. In this framework, the neural generator maps the local Hamiltonian couplings, multiplied by the evolution time, to the parameters of a brickwork quantum circuit using a rule shared across all sites, so that one neural generator applies to all the system sizes. For disordered transverse-field Ising chains, we train the network end to end on 12-qubit systems by maximizing state fidelity across Hamiltonians and evolution times.
The trained neural generator accurately reproduces the dynamics of unseen
Hamiltonians and product initial states and retains high fidelity
on 24-qubit systems without retraining. The same architecture supports high-fidelity circuit generation and
transfer to larger systems for other systems and imaginary-time evolution. These results establish a unifying framework for pretrained neural models that generate quantum circuits for quantum dynamics simulation.
\end{abstract}

\maketitle

\begin{figure*}[t]
\centering
\includegraphics[width=\textwidth]{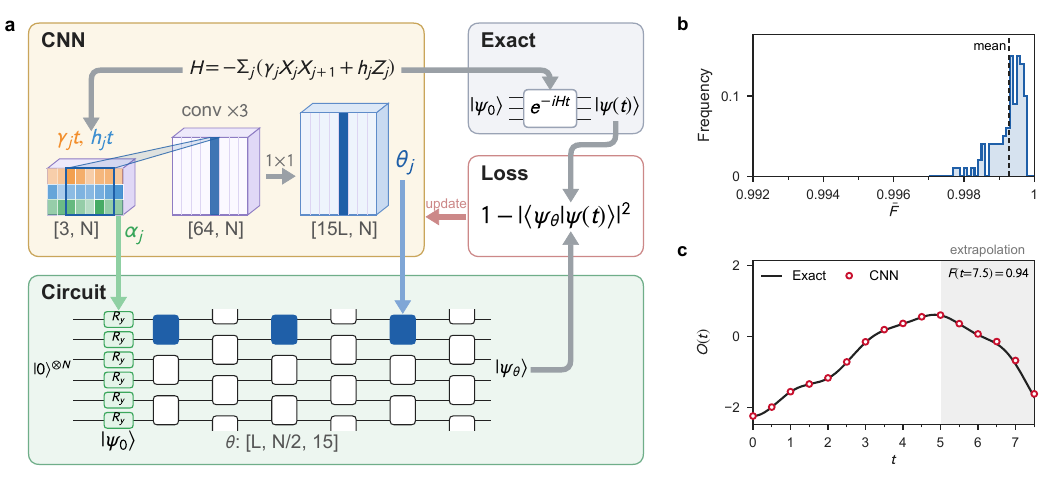}
\caption{\textbf{Framework, accuracy on unseen Hamiltonians and initial states, and extrapolation in time.} (a) The neural generator uses a CNN with circular convolutions to map the per-site
couplings $\gamma_jt$ and $h_jt$ of the Hamiltonian $H$ and the initial-state angles $\alpha_j$ to the parameters $\theta_j$ of an $L$-layer periodic brickwork circuit of SU(4) gates. The circuit acts on the initial state $|\psi_0\rangle=\bigotimes_jR_y(\alpha_j)|0\rangle$. Shapes are given below each stage. The blue path follows one
site $j$, from a kernel window on the input to the output column $\theta_j$
and the gates whose bond starts at $j$. The same $H$ defines the exact state
$|\psi(t)\rangle=e^{-iHt}|\psi_0\rangle$. The network weights are optimized end
to end by minimizing the infidelity $1-F=1-|\langle\psi_{\bm\theta}|\psi(t)\rangle|^2$ between the circuit output and the exact state,
averaged over many Hamiltonians and
times, with the gradient backpropagated through the circuit simulation to the network weights. (b), (c) Disordered TFIM with random tilted product initial states, $N=12$, $L=10$. (b) Distribution of the time-averaged fidelity $\bar F$ over 32 held-out times in $[0,5]$ for 100 unseen pairs of Hamiltonian and initial state. The dashed line marks the mean. (c) Total magnetization $O(t)=\sum_j\langle Z_j\rangle(t)$ for one unseen pair up to $t=7.5$, where $F=0.94$. The shaded region lies beyond the training window $t_{\max}=5$.}
\label{fig:framework}
\end{figure*}

\noindent
Simulating the dynamics of quantum many-body systems is a central motivation for quantum computing~\cite{feynman1982simulating,lloyd1996universal,georgescu2014quantum}.
Digital many-body dynamics has been demonstrated on quantum processors~\cite{smith2019simulating,kim2023evidence,lanyon2011universal}. A standard approach to quantum simulation typically constructs time evolution from the Hamiltonian using Trotter product formulas~\cite{trotter1959product,suzuki1976generalized}. Achieving high accuracy, however, generally requires many small time steps, leading to deep quantum circuits and a high implementation cost~\cite{childs2021theory,childs2018toward,preskill2018quantum}.
Variational approaches ~\cite{mcclean2016theory,cerezo2021variational,peruzzo2014variational,bharti2022noisy} based on the time-dependent variational principle offer an alternative by representing the evolving quantum state with a shallow parameterized circuit~\cite{li2017efficient,yuan2019theory,benedetti2021hardware}.
However, the circuit parameters must be updated sequentially along the time trajectory, with each update depending on the preceding time step ~\cite{lin2021real,barison2021efficient}. When parameter updates involve numerical optimization, poor local minima~\cite{you2021localminima,anschuetz2022quantum,liu2023randomgate,zhang2026localminima,bittel2021training} or barren plateaus with exponentially small gradients~\cite{mcclean2018barren,cerezo2021cost,wang2021noise,larocca2025barren,zhang2024localdepth,holmes2022expressibility} can further hinder convergence.
For disorder averages and parameter sweeps, these variational calculations
must be repeated for each Hamiltonian and initial state. The resulting formidable cost motivates learning a reusable rule for generating quantum circuits that prepare the time-evolved state $|\psi(t)\rangle$ across different instances.

Neural networks have become an essential part of the computational toolbox for studying quantum many-body systems. For example, they can represent ground-state wavefunctions~\cite{carleo2017solving,pfau2020abinitio,hermann2020deep} and 
predict circuit parameters for ground-state preparation~\cite{miao2024neural}.
Other applications include identifying phases from correlation
patterns~\cite{zhang2017quantumloop} or measurement
records~\cite{kim2025learningmipt,yu2026postselection} and guiding
quantum architecture search~\cite{zhang2022dqas,du2022architecture}
by estimating the performance of candidate circuits~\cite{zhang2021neuralpredictor}. 
Recent work on many-body dynamics has used neural quantum states to represent the wavefunction
over an entire time interval~\cite{sinibaldi2026galerkin,vandewalle2025timedependent} and to predict
its evolution under driving protocols~\cite{qi2026neuraloperator}.
The breadth of these applications raises the question of whether
machine learning method can also help simulate many-body dynamics with
quantum circuits.

Here we introduce a pretrained neural generator that produces quantum circuits for simulating many-body
dynamics across physical instances and system sizes. For the spin chains studied here, a convolutional neural network (CNN) maps local Hamiltonian parameters, initial-state information,
and evolution time to circuit parameters, and is trained end to end
by maximizing state fidelity across Hamiltonians and evolution times.
The rule is shared across all sites~\cite{cohen2016group},
allowing a model trained on small systems to generate circuits for
larger ones without retraining. For disordered transverse-field Ising chains, the neural generator accurately reproduces the dynamics of unseen Hamiltonians and product initial states throughout the training time window, obtaining circuit parameters in a single forward pass without further optimization. The same architecture also achieves high-fidelity circuit generation and transfer to larger systems for disordered XYZ dynamics and imaginary-time evolution.

\vspace{\baselineskip}
\noindent {\fontsize{12}{14}\selectfont \textbf{Results}}

\noindent {\fontsize{10}{14}\selectfont \textbf{Setting and network}}

\noindent
We consider an ensemble of disordered transverse-field Ising chains (TFIM) of $N$ qubits with periodic boundary conditions,
\begin{equation}
H^{(m)}=-\sum_{j=1}^{N}\left[\gamma_j^{(m)}X_jX_{j+1}+h_j^{(m)}Z_j\right],
\label{eq:H}
\end{equation}
where $\gamma^{(m)}_j,h^{(m)}_j\sim U[-1,1]$ are drawn independently for each site $j$ and sample $m$. Disordered chains of this type show a rich range of static and dynamical behaviour \cite{fisher1995critical,abanin2019colloquium}. As initial states we use random tilted product states $|\psi_0^{(m)}\rangle=\bigotimes_jR_y(\alpha^{(m)}_j)|0\rangle$, in which every qubit of every sample is rotated by its own random angle $\alpha^{(m)}_j\sim U[-\pi,\pi)$, so that all spins lie in the $xz$ plane. The target is $|\psi^{(m)}(t)\rangle=e^{-iH^{(m)}t}|\psi_0^{(m)}\rangle$. The variational circuit $U(\bm\theta)$ consists of $L$ brickwork layers of general two-qubit SU(4) gates on the nearest-neighbour bonds of the ring, a standard and expressive ansatz for many-body states \cite{lin2021real,haghshenas2022variational,tepaske2023optimal}, each parameterized by 15 real numbers via the KAK decomposition \cite{kraus2001optimal,vatan2004optimal,khaneja2001cartan} described in \textbf{Methods}, and acts on $|\psi_0^{(m)}\rangle$.

Figure~\ref{fig:framework}(a) summarizes the framework. Since $H$ is linear in the couplings, $e^{-iHt}=\exp[i\sum_j(\gamma_jt\,X_jX_{j+1}+h_jt\,Z_j)]$ depends on $\bm\gamma$, $\bm h$ and $t$ only through the $2N$ products $\gamma_jt$ and $h_jt$. At every site $j$ the neural generator reads these products together with the tilt angle $\alpha_j$ of the initial state, and it outputs the parameters of the circuit. The CNN employs convolutions along the chain, applying the same local rule at every site, with each gate depending only on inputs from its local neighborhood, the region shaded in Fig.~\ref{fig:framework}(a). The generated circuit acts on $|\psi_0\rangle$, and its output $|\psi_{\bm\theta}\rangle$ is compared with the exact state through the fidelity $F=|\langle\psi_{\bm\theta}|\psi(t)\rangle|^2$. The weights of the neural generator are trained by minimizing $1-F$ averaged over training Hamiltonians and times, with the gradient propagated through the circuit simulation into the neural network. The architecture of the neural generator and the training details are given in \textbf{Methods}.

Unless stated otherwise we train at $N=12$ with $L=10$ layers on an equispaced time grid in $[0,5]$. All results below are evaluated on Hamiltonians and initial states that were never seen in training and, unless stated otherwise, at times that are not in the training grid.

\vspace{\baselineskip}
\noindent {\fontsize{10}{14}\selectfont \textbf{One network for all Hamiltonians, initial states and times}}

\noindent
We first test whether the neural generator can produce accurate circuits for unseen Hamiltonians and initial states. Figure~\ref{fig:framework}(b) shows the distribution of the time-averaged fidelity over unseen pairs of Hamiltonian and initial state for the random tilted product states, in which both the couplings and the initial state change from sample to sample. The distribution is narrowly concentrated near unit fidelity, indicating consistently accurate predictions across the held-out pairs. Within the training window the magnetization $O(t)$ in Fig.~\ref{fig:framework}(c) follows the exact curve. These results demonstrate high-fidelity generalization
to unseen Hamiltonian--initial-state pairs. 

Beyond the training time window, the accuracy depends primarily on how far the inputs $\lambda_j t$ ($\lambda_j=\gamma_j,h_j$) extend beyond the training range $[-5,5]$, rather than on $t$ alone. As shown in Fig.~\ref{fig:framework}(c), the fidelity is still $0.94$ at $t=7.5$, and over 100 unseen pairs the fidelity at $t=7.5$ decreases with the excess of the inputs beyond this range (see the Supplemental Material, SM). Weakly coupled Hamiltonians can therefore be followed past $t_{\max}$, and the usable time window can be enlarged simply by training on a wider range of $\lambda_jt$.

\vspace{\baselineskip}
\noindent {\fontsize{10}{14}\selectfont \textbf{The role of end-to-end training}}

\begin{figure}
\centering
\includegraphics[width=0.46\textwidth]{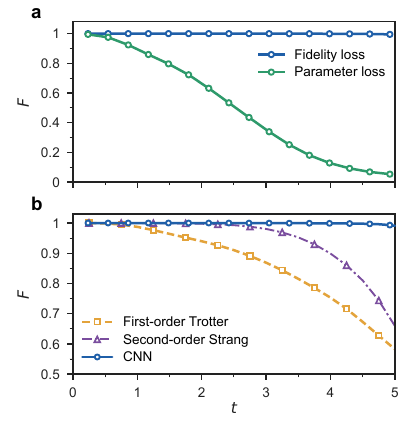}
\caption{\textbf{Role of end-to-end training and learned gate corrections.} Disordered TFIM with the N\'eel initial state, $N=12$, and a neural generator trained on $t\in[0,5]$ to produce circuits with $L=10$ layers.  (a) Fidelity $F$ on unseen Hamiltonians at held-out times for networks trained on the fidelity of the generated state or by regression on parameters from per-instance optimization. (b) Mean fidelity over 20 unseen Hamiltonians for first-order Trotter circuits, second-order Strang circuits, and circuits produced by the neural generator. }
\label{fig:training}
\end{figure}

\begin{figure*}[t]
\centering
\includegraphics{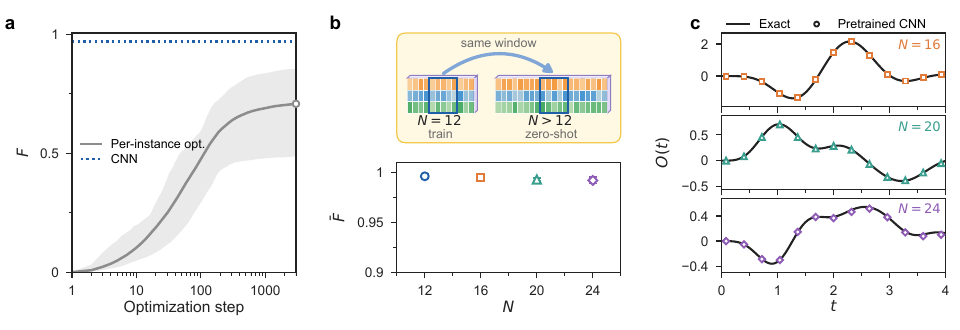}
\caption{\textbf{Disordered XYZ chains, per-instance optimization and zero-shot transfer to larger systems.} Disordered XYZ chain with the N\'eel state, $L=20$, network trained at $N=12$ on $t\in[0,4]$. (a) Fidelity of per-instance optimization at $t=4$ for 10 unseen Hamiltonians at $N=12$, started from small random parameters, versus the number of optimization steps. The line is the mean of the best fidelity reached so far and the band spans the Hamiltonians. The dotted line is the mean fidelity of the circuit produced by the neural generator without any optimization. (b) Top, the network slides the same kernel window along the input, so the window trained at $N=12$ is applied unchanged to a longer chain. Bottom, time-averaged fidelity over 25 held-out times versus $N$ for the network trained at $N=12$ and applied without retraining, averaged over 20 Hamiltonians for $N\le20$ and for $N=24$. Error bars give the standard deviation over Hamiltonians. (c) Total magnetization $O(t)$ at $N=16$, $20$ and $24$, from top to bottom, for one Hamiltonian each whose time-averaged fidelity is closest to the average in (b). Each size has the color of its point in (b).}
\label{fig:transfer}
\end{figure*}

\begin{figure*}[t]
\centering
\includegraphics{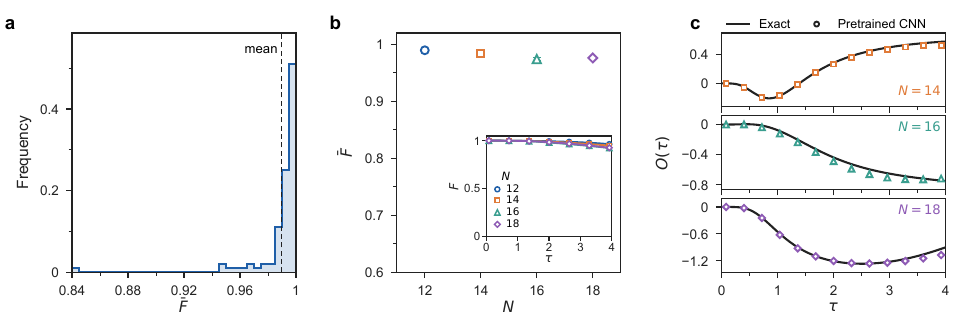}
\caption{\textbf{Imaginary-time evolution and zero-shot transfer to larger systems.} Disordered TFIM with the N\'eel state, $L=18$, network trained at $N=12$ on $\tau\in[0,4]$. The target is the normalized state $e^{-H\tau}|\psi_0\rangle/\|e^{-H\tau}|\psi_0\rangle\|$. (a) Distribution of the time-averaged fidelity $\bar F$ over 25 held-out times in $[0,4]$ for 100 unseen Hamiltonians at $N=12$. The dashed line marks the mean. (b) Time-averaged fidelity versus $N$ for the network trained at $N=12$ and applied without retraining, averaged over 100 Hamiltonians per size. Error bars give the standard error of the mean. The inset shows the mean fidelity $F(\tau)$ for each $N$. (c) Total magnetization $O(\tau)=\sum_j\langle Z_j\rangle(\tau)$ of the normalized state at $N=14$, $16$ and $18$, from top to bottom, for one Hamiltonian each whose time-averaged fidelity is closest to the average in (b). Each size has the color of its point in (b).}
\label{fig:imag}
\end{figure*}

\noindent
We next investigate how the training objective affects the accuracy of the generated circuits.
We fix the initial state to the N\'eel state $|0101\cdots01\rangle$, the member of the tilted family with $\alpha_j$ alternating between $0$ and $\pi$. 

Figure~\ref{fig:training}(a) compares end-to-end training with parameter regression. A natural alternative to our end-to-end loss is to first optimize a circuit for each training Hamiltonian and time (per-instance optimization) and then train the network to reproduce these parameters from the Hamiltonian parameters and evolution time by regression.  The network is trained to minimize the squared distance $\|\bm\theta_{\rm net}-\hat{\bm\theta}\|^2$ between its output $\bm\theta_{\rm net}$ and these reference parameters $\hat{\bm\theta}$. With the same architecture and training setup, the fidelity of the parameter-matching network deteriorates with time and approaches zero near the end of the training window, whereas the end-to-end training maintains high fidelity throughout. This difference in performance highlights an intrinsic limitation of parameter regression. Per-instance optimization can become trapped in local minima, and regression trains the network to reproduce the resulting reference solutions. End-to-end training bypasses these solutions and their associated local minima by directly maximizing state fidelity across Hamiltonians and times, allowing the network to find high-fidelity circuits without being restricted to bad local minimum.

\vspace{\baselineskip}
\noindent {\fontsize{10}{14}\selectfont \textbf{Outperforming Trotter by absorbing the BCH error}}

\noindent
To understand how the circuits learned by end-to-end training
maintain high fidelity, we compare their performance with that of
first-order Trotter and second-order Strang circuits~\cite{strang1968construction}.
Both approximate the evolution by alternating between the noncommuting
even- and odd-bond parts of the Hamiltonian. With a fixed number of steps,
each step spans a longer interval as $t$ increases, and the splitting
error grows. For the same N\'eel initial state, Fig.~\ref{fig:training}(b)
shows a visible drop in mean fidelity around $t=1$ for the first-order
Trotter circuit and around $t=3$ for the Strang circuit.
By $t=5$, the mean fidelities of both circuits have fallen to around
$0.6$, while that of the generated circuits remains near unity.
The analysis in the SM helps explain this difference.
The learned circuits retain the dominant $XX$ and $Z$ rotations and
incorporate local corrections consistent with the leading error in the
Baker--Campbell--Hausdorff (BCH) expansion of a Strang
step~\cite{childs2021theory}. For example, although the original Hamiltonian contains no $YY$ interaction,
the learned $YY$ angle on bond $(j,j+1)$ contains a term proportional
to $\gamma_j h_j h_{j+1}t^3$, as expected from a nested commutator
involving the $XX$ bond and the $Z$ fields on sites $j$ and $j+1$.
This correspondence suggests that the learned circuit partially
compensates for the even--odd splitting error without adding circuit
layers.

\vspace{\baselineskip}
\noindent {\fontsize{10}{14}\selectfont \textbf{Disordered XYZ chains and zero-shot transfer to larger systems}}

\noindent
To demonstrate the generality of our approach, we further consider disordered XYZ chains. For the disordered XYZ chain $H=-\sum_j(J^x_jX_jX_{j+1}+J^y_jY_jY_{j+1}+J^z_jZ_jZ_{j+1})$ with all $J\sim U[-1,1]$ and no fields, the network architecture is unchanged apart from its input, which now holds $J^x_jt$, $J^y_jt$, $J^z_jt$ and $\alpha_j$ per site. For the Néel initial state, the network achieves fidelities close to unity on unseen Hamiltonians throughout the training window, as in the disordered TFIM.

Per-instance optimization from a random start performs poorly here, as shown in Fig.~\ref{fig:transfer}(a). At the end of the training window, we optimize circuits of the same depth for unseen Hamiltonians using Adam and small random initial parameters, so that the circuits begin close to the identity \cite{grant2019initialization} (see \textbf{Methods}). After 3000 optimization steps, even the best-performing instance remains below the mean fidelity achieved by the neural generator without further optimization.  

We next examine generalization across system sizes.
Since the network weights do not depend on $N$, the neural generator
can generate circuits for larger chains without retraining, using
the same convolutional rule shown at the top of
Fig.~\ref{fig:transfer}(b). Across the system sizes in Fig.~\ref{fig:transfer}(b),
the time-averaged fidelity remains close to unity.
It decreases very slowly with size $N$ and changes little at the largest tested sizes. For typical Hamiltonians, the magnetization follows the exact dynamics at all sizes, as illustrated in Fig.~\ref{fig:transfer}(c).  The transfer is even more accurate for the disordered TFIM with random tilted product states, whose time-averaged fidelity remains nearly unchanged when the system size is doubled relative to training (see SM).

\vspace{\baselineskip}
\noindent {\fontsize{10}{14}\selectfont \textbf{Beyond real time: imaginary-time evolution}}

\noindent
The same architecture is also capable of simulating imaginary-time evolution \cite{mcardle2019variational,motta2020determining}, which is used to prepare ground and thermal states. Since $e^{-H\tau}$ is not unitary, the target is the normalized state $e^{-H\tau}|\psi_0\rangle/\|e^{-H\tau}|\psi_0\rangle\|$, which the unitary circuit prepares directly. Unlike real time, this target has no direct Trotter construction, and existing methods, quantum imaginary-time evolution \cite{motta2020determining} and its variational form \cite{mcardle2019variational}, must build it step by step for each Hamiltonian. We train a network on the disordered TFIM of Eq.~\eqref{eq:H} with the N\'eel state, using the inputs $\gamma_j\tau$, $h_j\tau$ and $\alpha_j$ and the same architecture as for real time. The training size and imaginary-time window are specified in Fig.~\ref{fig:imag}. The distribution of time-averaged fidelities in Fig.~\ref{fig:imag}(a)
is concentrated near unity. The mean fidelity decreases gradually with imaginary time, with larger errors than in real-time evolution, indicating that imaginary-time evolution is more challenging at this circuit depth.

As in real time, the neural generator transfers to larger systems without retraining. Figure~\ref{fig:imag}(b) shows a modest reduction in time-averaged fidelity beyond the training size, with no clear further decline between the two largest tested sizes. For typical Hamiltonians the magnetization $O(\tau)$ follows the exact relaxation at all three sizes, as shown in Fig.~\ref{fig:imag}(c), with small deviations at large $\tau$. Moreover, we demonstrate that our neural generator enables high-fidelity ground-state preparation and transfers to larger systems without retraining (see SM).

\vspace{\baselineskip}
\noindent {\fontsize{12}{14}\selectfont \textbf{Discussion}}

\noindent
We have shown that a single pretrained neural generator generates high-fidelity brickwork circuits for the dynamics of spin chains across Hamiltonians
in the ensemble, tilted product initial states and evolution times within the training window, and transfers to systems larger than those used for training. End-to-end training on the fidelity of the generated state is central to this approach, as the comparison with parameter matching in Fig.~\ref{fig:training}(a) shows. Feeding the products $\lambda_jt$ builds the dependence of the propagator on couplings and time into the input, and the locality of the network allows the transfer to larger systems. The optimization cost is thus shifted from repeated per-instance
optimization to one-time classical pretraining, which requires exact reference states only at the training system size. Generating a circuit then costs a single forward pass of the neural generator, so the same neural weights serve whole families of problems, such as disorder averages, scans of a coupling or dense grids of times, at no additional optimization cost. The same architecture also supports imaginary-time evolution
and ground-state preparation, and the trained models transfer to larger systems without retraining.

Two future directions appear most promising. First, the neural generator could be extended to mixed-state dynamics using the Uhlmann fidelity as the training objective~\cite{uhlmann1976transition,jozsa1994fidelity}. Second, the neural generator can be implemented with different neural architectures. For example, a graph neural network~\cite{gori2005graph,scarselli2009graph} could replace the CNN used here and predict circuit parameters for each bond of a lattice by passing messages between neighboring sites.

\vspace{\baselineskip}
\noindent {\fontsize{12}{14}\selectfont \textbf{Methods}}

\noindent {\fontsize{10}{14}\selectfont \textbf{Circuit}}

\noindent The circuit has $L$ brickwork layers of SU(4) gates on even and odd nearest-neighbour bonds of the ring, with $NL/2$ gates in total. The gate on bond $(j,j+1)$ is written in the KAK form
\begin{equation}
\begin{split}
U_{j,j+1}={}&\bigl(V_1^{(j)}\otimes V_2^{(j+1)}\bigr)\,e^{-i(aX_jX_{j+1}+bY_jY_{j+1}+cZ_jZ_{j+1})}\\
&\times\bigl(V_3^{(j)}\otimes V_4^{(j+1)}\bigr),
\end{split}
\end{equation}
where the superscript labels the qubit on which $V_k$ acts and $V_k=R_z(\phi_k)R_y(\vartheta_k)R_z(\omega_k)$, with $R_y(\vartheta)=e^{-i\vartheta Y/2}$ and $R_z(\phi)=e^{-i\phi Z/2}$. Each gate thus has $6+3+6=15$ real parameters. We simulate the quantum circuits using the TensorCircuit-NG
software package~\cite{zhang2023tensorcircuit,zhang2026tensorcircuitng}.

\vspace{\baselineskip}
\noindent {\fontsize{10}{14}\selectfont \textbf{Network}}

\noindent The input of each sample is an array $x^{(0)}$ of shape $[3,N]$ with one column per site. For the disordered TFIM with the random tilted product states, its rows are
\begin{equation}
x^{(0)}_{1,j}=\gamma_jt,\qquad x^{(0)}_{2,j}=h_jt,\qquad x^{(0)}_{3,j}=\alpha_j,
\end{equation}
where the tilt angle $\alpha_j$ of the initial state is not multiplied by $t$. The body of the network consists of $D=3$ circular convolutions with kernel size $K=5$ and $C=64$ channels,
\begin{equation}
\begin{split}
x^{(d)}_{c,j}={}&\mathrm{GELU}\Big(b^{(d)}_c+\sum_{c'}\sum_{s=-2}^{2}W^{(d)}_{cc's}\,x^{(d-1)}_{c',j+s}\Big),\\
&d=1,\dots,D,
\end{split}
\label{eq:conv}
\end{equation}
where site indices are taken modulo $N$, $\mathrm{GELU}(z)=z\,\Phi(z)$ with $\Phi$ the standard normal cumulative distribution function \cite{hendrycks2016gaussian}, and the sum over $c'$ runs over the 3 input rows for $d=1$ and over the $C$ channels otherwise. For the disordered XYZ chain the input has the four rows $J^x_jt$, $J^y_jt$, $J^z_jt$ and $\alpha_j$. For imaginary time the rows are $\gamma_j\tau$, $h_j\tau$ and $\alpha_j$. The weights $W^{(d)}$ and biases $b^{(d)}$ are the same at every site. Each convolution widens the window by $(K-1)/2=2$ sites, so $x^{(D)}_{c,j}$ depends only on inputs with $|j'-j|\leq D(K-1)/2=6$. A final $1\times1$ convolution maps the $C$ features of each site to $15L$ numbers,
\begin{equation}
\theta_{l,p,j}=b^{\rm out}_{lp}+\sum_{c=1}^{C}W^{\rm out}_{lpc}\,x^{(D)}_{c,j},\qquad p=1,\dots,15,
\label{eq:head}
\end{equation}
so the output has shape $[15L,N]$. The weights $W^{\rm out}$ and biases $b^{\rm out}$ of this layer are initialized to zero, so that $\bm\theta=0$ and the circuit is the identity at initialization, except for imaginary time, where we use small Gaussian weights with standard deviation $10^{-2}$. The gate on bond $(q,q+1)$ of layer $l$ takes the 15 parameters $\theta_{l,p,q}$ of its left site, with $q=2k+(l\bmod2)$ and $k=0,\dots,N/2-1$, which gives the $[L,N/2,15]$ circuit parameters of Fig.~\ref{fig:framework}(a). Since Eqs.~\eqref{eq:conv} and \eqref{eq:head} use the same weights at every site and the convolutions are circular, a cyclic shift of the input columns shifts the circuit parameters by the same number of sites, and no weight depends on $N$. 

\vspace{\baselineskip}
\noindent {\fontsize{10}{14}\selectfont \textbf{Training and evaluation}}

\noindent The network is trained on the fidelity loss $\mathcal{L}_F$ or, for comparison, on the parameter loss $\mathcal{L}_\theta$,
\begin{align}
\mathcal{L}_F&=1-\overline{F},
\label{eq:lossF}\\
\overline{F}&=\frac{1}{BT}\sum_{m=1}^{B}\sum_{k=0}^{T-1}F_m(t_k),\nonumber\\
\mathcal{L}_{\theta}&=\frac{1}{BT}\sum_{m=1}^{B}\sum_{k=0}^{T-1}\big\|\bm\theta^{(m)}_{\rm net}(t_k)-\hat{\bm\theta}^{(m)}(t_k)\big\|^2,
\label{eq:lossP}
\end{align}
where $F_m(t_k)=|\langle\psi_{\bm\theta}^{(m)}(t_k)|\psi^{(m)}(t_k)\rangle|^2$ for sample $m$ of a mini-batch of size $B$. The $T$ training times are $t_k=kt_{\max}/(T-1)$ for $k=0,\ldots,T-1$. The targets $\hat{\bm\theta}$ of $\mathcal{L}_\theta$ come from per-instance optimization (see below), and $\mathcal{L}_\theta$ is used only for Fig.~\ref{fig:training}(a). We use Adam \cite{kingma2015adam} with an exponentially decayed learning rate. We test at a set of held-out times, none of which is a training time. The mean of $F$ over these times is the time-averaged fidelity. Model-specific settings are listed in Table~S1 of the SM.

\vspace{\baselineskip}
\noindent {\fontsize{10}{14}\selectfont \textbf{Per-instance optimization baseline}}

\noindent For the disordered XYZ comparison in Fig.~\ref{fig:transfer}(a), the $L=20$ brickwork circuit is optimized on the infidelity to the exact state for a single Hamiltonian and time. For the disordered XYZ chain at $t=4$ we run $3000$ steps with learning rate $0.01$ from parameters drawn from a Gaussian of standard deviation $0.1$. The regression targets $\hat{\bm\theta}$ of $\mathcal{L}_\theta$ for Fig.~\ref{fig:training}(a) are obtained by per-instance optimization on the training-time grid for the $L=10$ circuit and all 6400 training Hamiltonians. We use $400$ Adam steps with learning rate $0.01$ at each nonzero training time. Their mean infidelity is $1.1\times10^{-4}$. 

\vspace{\baselineskip}
\noindent {\fontsize{12}{14}\selectfont \textbf{Data availability}}

\noindent The numerical data for this study are deposited on
Zenodo~\cite{yu2026data}.

\vspace{\baselineskip}
\noindent {\fontsize{12}{14}\selectfont \textbf{Code availability}}

\noindent The code used in this study is deposited on
Zenodo~\cite{yu2026data}.

\vspace{\baselineskip}
\noindent {\fontsize{12}{14}\selectfont \textbf{References}}

\bibliography{reference}

\clearpage

\vspace{\baselineskip}
\noindent {\fontsize{12}{14}\selectfont \textbf{Acknowledgements}}

\noindent We acknowledge the support by the Ministry of Science and Technology  (Grant No. 2022YFA1403900), the National Natural Science Foundation of China (Grant No. NSFC-12494594) and the New Cornerstone Science Foundation. HY is also supported by the International Young Scientist Fellowship of Institute of Physics Chinese Academy of Sciences (No.202407). SXZ acknowledges the support
from Innovation Program for Quantum Science and
Technology (2024ZD0301700), the National Natural Science Foundation of China (No. 12574546), and the Chinese Academy of Sciences (No. XDB1680201 and No. YSBR-150).

\vspace{\baselineskip}
\noindent {\fontsize{12}{14}\selectfont \textbf{Author contributions}}

\noindent H.Y., J.P.H., and S.-X.Z. conceived the project and designed the research. H.Y. performed the numerical calculations and data analysis under the supervision of S.-X.Z. and J.P.H. All authors wrote the manuscript and discussed the results.

\vspace{\baselineskip}
\noindent {\fontsize{12}{14}\selectfont \textbf{Competing interests}}

\noindent The authors declare no competing interests.

\end{document}

\renewcommand{\thefigure}{S\arabic{figure}}
\setcounter{figure}{0}
\renewcommand{\thetable}{S\arabic{table}}
\setcounter{table}{0}
\renewcommand{\theequation}{S\arabic{equation}}
\setcounter{equation}{0}
\renewcommand{\thesection}{\Roman{section}}
\setcounter{section}{0}
\setcounter{secnumdepth}{4}

\title{Supplemental Material for ``Pretrained Neural Generation of Quantum Circuits for Many-Body Dynamics''}

\author{Hui Yu}
\affiliation{Beijing National Laboratory for Condensed Matter Physics and Institute of Physics, Chinese Academy of Sciences, Beijing 100190, China}

\author{Jiangping Hu}
\email{jphu@iphy.ac.cn}
\affiliation{Beijing National Laboratory for Condensed Matter Physics and Institute of Physics, Chinese Academy of Sciences, Beijing 100190, China}
\affiliation{New Cornerstone Science Laboratory, Institute of Physics, Chinese Academy of Sciences, Beijing 100190, China}

\author{Shi-Xin Zhang}
\email{shixinzhang@iphy.ac.cn}

\affiliation{Beijing National Laboratory for Condensed Matter Physics and Institute of Physics, Chinese Academy of Sciences, Beijing 100190, China}
\maketitle

\tableofcontents

%=====================================================================
\section{More results for the disordered transverse-field Ising model (TFIM)}
\label{sec:tfim}

\subsection{N\'eel initial state}
\label{sec:tfim_neel}

\begin{figure*}[t]
\centering
\includegraphics[width=0.88\textwidth]{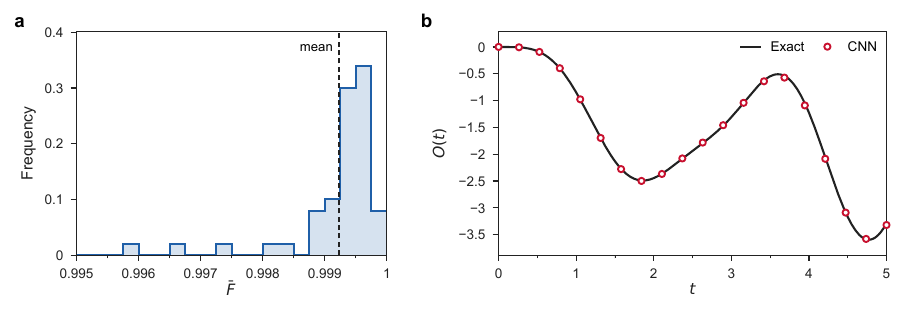}
\caption{\textbf{Accuracy for the N\'eel state.} Disordered TFIM with the N\'eel state $|0101\cdots01\rangle$, $N=12$, $L=10$, with the network trained using the fidelity loss over $t\in[0,5]$. (a) Distribution of the time-averaged fidelity $\bar F$ over 30 held-out times in $[0,5]$ for 50 unseen Hamiltonians. The dashed line marks the mean. (b) Total magnetization $O(t)=\sum_j\langle Z_j\rangle(t)$ for the unseen Hamiltonian whose $\bar F$ in (a) is closest to the mean. The line is the exact dynamics and the circles show the magnetization obtained from the generated circuit at 20 equispaced times.}
\label{fig:neel}
\end{figure*}

Figure~\ref{fig:neel} shows the accuracy of a convolutional neural network (CNN) trained with the N\'eel initial state and $L=10$ circuit layers, using the settings in Table~\ref{tab:settings}. Its third input row $\alpha_j$ is the same alternating pattern of $0$ and $\pi$ for every sample, so only $\gamma_jt$ and $h_jt$ vary. We evaluate 50 held-out Hamiltonians at the midpoints of 30 equal bins of $[0,5]$, none of which lies on the training grid. The time-averaged fidelities in Fig.~\ref{fig:neel}(a) are close to unity, comparable to those for random tilted product states in Fig.~1(b) of the main text. The largest fidelity losses occur late in the training window. For the representative Hamiltonian in Fig.~\ref{fig:neel}(b), the circuit reproduces the magnetization throughout the window, with a maximum absolute error of about $0.04$ over the plotted times.

\subsection{\texorpdfstring{{Circuit-depth dependence}}{Circuit-depth dependence}}
\label{sec:circuit_depth}

\begin{figure}[htbp]
\centering
\includegraphics[width=3.2in]{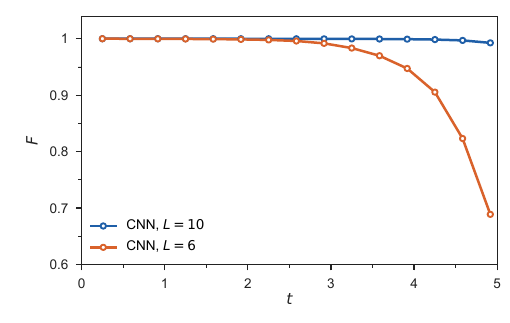}
\caption{\textbf{Role of circuit depth.} Disordered TFIM with the N\'eel initial state, $N=12$, and fidelity $F$ averaged over 10 unseen Hamiltonians at held-out times. The neural generators produce circuits with $L=10$ and $L=6$ layers and are trained with the same ensemble, batch size, number of epochs and learning-rate schedule, as listed in Table~\ref{tab:settings}.}
\label{fig:circuit_depth}
\end{figure}

To isolate the role of circuit depth for the learning performance, we fix the initial state to the N\'eel state $|0101\cdots01\rangle$ and compare neural generators trained to produce circuits with $L=6$ and $L=10$ layers, respectively. Under the same training protocol, the fidelity of the $L=6$ network deteriorates markedly at late times in Fig.~\ref{fig:circuit_depth}, whereas the $L=10$ network remains accurate throughout the training window. Yet the same shallow circuit reaches high fidelity under per-instance optimization. For each Hamiltonian and time, we minimize the infidelity to the exact state using $1500$ Adam steps per run at a learning rate of $0.02$, keeping the best result from three random initializations. These results show that the shallow circuit can represent the target states; the difficulty lies in learning parameters that work across the whole family of Hamiltonians and times. The additional circuit layers appear to ease this difficulty, while the trained network generates circuits without further optimization at test time.

\subsection{Extrapolation in time for tilted product states}
\label{sec:tfim_extrap}

\begin{figure*}[t]
\centering
\includegraphics[width=0.9\textwidth]{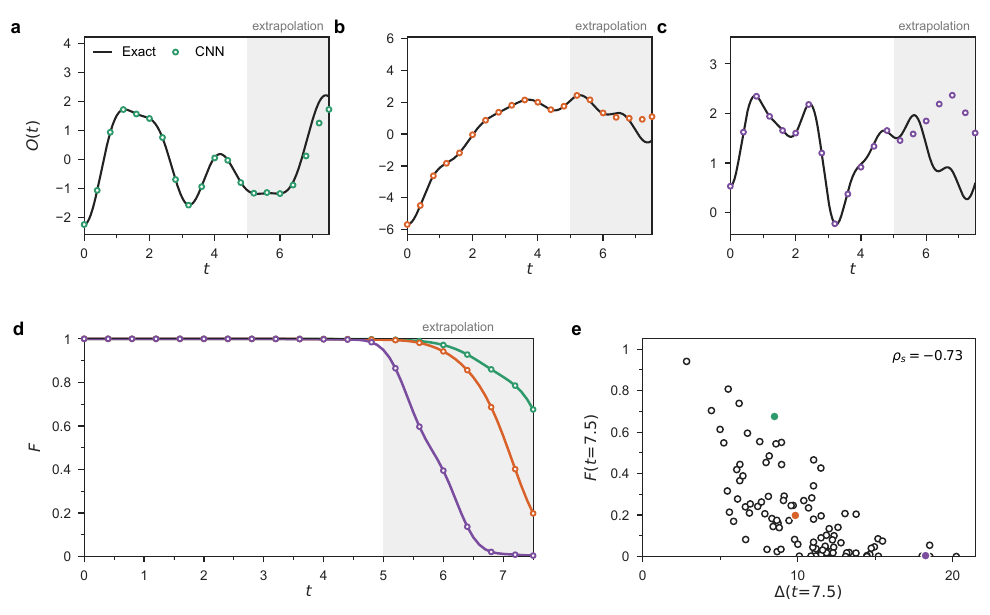}
\caption{\textbf{Extrapolation beyond the training window.} Disordered TFIM with random tilted product states, $N=12$, $L=10$, using the network trained on $t\in[0,5]$. The shaded regions lie beyond $t_{\max}=5$. (a)--(c) Total magnetization $O(t)$ for three unseen Hamiltonian--initial-state pairs, ordered by decreasing fidelity at $t=7.5$. The black lines show the exact dynamics. The green, orange and purple circles show the magnetization predicted by the generated circuits in (a), (b) and (c), respectively. (d) Fidelity $F(t)$ for the same three pairs, using the same colors and marker times. (e) Fidelity at $t=7.5$ versus the total input excess $\Delta(7.5)$ for 100 unseen pairs (open circles). Here $\Delta(t)=\sum_j\max(|\lambda_jt|-5,0)$ sums the amounts by which the $2N$ coupling inputs exceed the training range $[-5,5]$. The three filled circles identify the examples in (a)--(c). The Spearman rank correlation $\rho_s$ is computed for the 100-pair ensemble.}
\label{fig:extrap}
\end{figure*}

The network is trained on $t\in[0,5]$. Since $|\gamma_j|,|h_j|\le1$ in training, all coupling inputs $\lambda_jt$ ($\lambda_j=\gamma_j,h_j$) lie in $[-5,5]$, and the network interpolates reliably within the training window. Beyond $t_{\max}$, the accuracy varies across Hamiltonians and tends to decline as more coupling inputs leave $[-5,5]$ or extend further beyond its edges. We measure this by the total excess $\Delta(t)=\sum_j\max(|\lambda_jt|-5,0)$.

The three examples in Fig.~\ref{fig:extrap}(a)--(c) illustrate the variation in extrapolation accuracy. Among these examples, the unseen Hamiltonian--initial-state pair with the smallest input excess has the highest fidelity at $t=7.5$, whereas the pair with the largest excess shows the earliest and largest deviations in magnetization. The fidelity curves for these three pairs in Fig.~\ref{fig:extrap}(d) separate rapidly beyond the training window. Over the 100 unseen pairs, the mean fidelity drops sharply beyond the training window and falls to about $0.2$ by $t=7.5$. Across the full set of pairs in Fig.~\ref{fig:extrap}(e), the fidelity at $t=7.5$ is negatively correlated with the total excess ($\rho_s\simeq-0.73$). At the same extrapolation time, predictions tend to be more accurate for pairs whose scaled couplings lie closer to the training range. 

\subsection{Couplings outside the training range}
\label{sec:tfim_ood}

\begin{figure*}[t]
\centering
\includegraphics[width=0.86\textwidth]{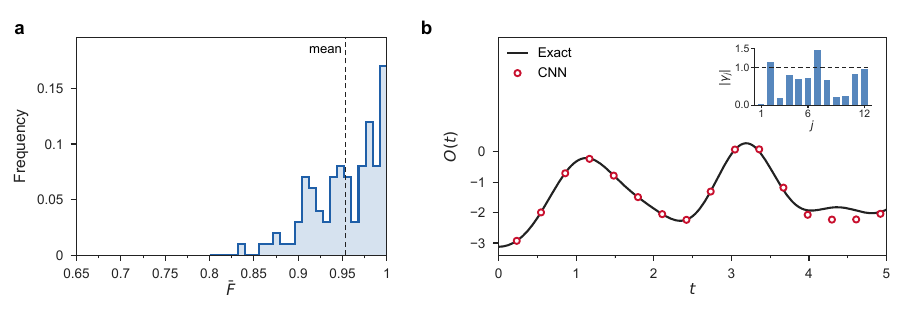}
\caption{\textbf{Couplings outside the training range.} Disordered TFIM with random tilted product states, $N=12$, $L=10$, the network of Fig.~1 of the main text, trained with $\gamma_j\sim U[-1,1]$ on $t\in[0,5]$ and tested with $\gamma_j\sim U[-1.5,1.5]$. (a) Distribution of the time-averaged fidelity $\bar F$ over the 32 held-out times in $[0,5]$ for 100 unseen pairs. The dashed line marks the mean. (b) Total magnetization $O(t)$ for the pair whose $\bar F$ in (a) is closest to the mean. The line is the exact dynamics and the circles show the magnetization obtained from the generated circuit at the held-out times. The inset shows $|\gamma_j|$ of this pair, with the dashed line at the edge $|\gamma_j|=1$ of the training range.}
\label{fig:ood}
\end{figure*}

We next broaden the bond-coupling distribution to $\gamma_j\sim U[-1.5,1.5]$ at inference time while keeping $t$ within the training window. The time-averaged fidelities in Fig.~\ref{fig:ood}(a) are lower than those obtained with couplings drawn from the training range, with most of the loss developing at late times. For the representative pair in Fig.~\ref{fig:ood}(b), the circuit reproduces the magnetization early in the window, with visible deviations near its end.

\subsection{Transfer to larger systems for tilted product states}
\label{sec:tfim_transfer}

\begin{figure*}[t]
\centering
\includegraphics[width=0.75\textwidth]{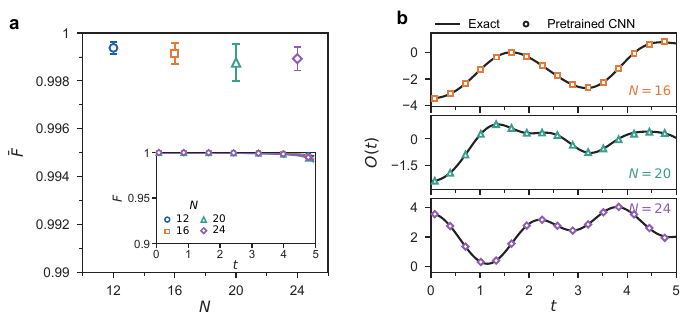}
\caption{\textbf{Zero-shot transfer for random tilted product states.} Disordered TFIM with random tilted product states and circuit depth $L=10$, using a neural generator trained at $N=12$ on $t\in[0,5]$ and applied to larger systems without retraining. (a) Time-averaged fidelity over 32 held-out times in $[0,5]$ versus $N$, averaged over 15 unseen Hamiltonian--initial-state pairs at each system size ($N=12$, $16$, $20$ and $24$). Error bars give the standard deviation over pairs. The inset shows the mean fidelity $F(t)$ for each $N$. (b) Total magnetization $O(t)$ at $N=16$, $20$ and $24$, from top to bottom, for a representative pair at each size, chosen to have a time-averaged fidelity closest to the mean in (a). The line is the exact dynamics and the symbols show the magnetization obtained from the generated circuits. Colors match those in (a).}
\label{fig:transfer_rot}
\end{figure*}

We apply the neural generator trained on $N=12$ sites to larger disordered TFIM chains without retraining, keeping the circuit depth fixed at $L=10$. At each size, we evaluate 15 unseen Hamiltonian--initial-state pairs at 32 held-out times. We draw the couplings $\gamma_j,h_j$ independently from $U[-1,1]$ and the tilt angles $\alpha_j$ from $U[-\pi,\pi)$. We compute the exact reference states by applying $e^{-iHt}$ to $|\psi_0\rangle$ with a sparse representation of $H$. Figure~\ref{fig:transfer_rot}(a) shows that the mean time-averaged fidelity varies by less than $0.001$ across the four sizes and is still $0.9989$ when the chain length is doubled to $N=24$. The inset shows that the fidelity loss is largest near the end of the training window. The representative magnetization traces in Fig.~\ref{fig:transfer_rot}(b) follow the exact dynamics at all three transfer sizes.

%=====================================================================
\section{Structure of Circuit Parameters}
\label{sec:gates}

\begin{figure}[t]
\centering
\includegraphics[width=3.4in]{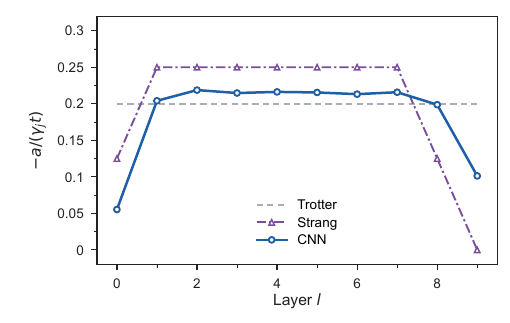}
\caption{\textbf{Layer dependence of the learned $XX$ rotations.} Disordered TFIM with the N\'eel state, $N=12$, $L=10$, using the network of Fig.~2 of the main text trained on $t\in[0,5]$. The circles show the slope $-s_l$ obtained by fitting the $XX$ angle $a=s_l\gamma_jt+\mathrm{const}$ over all gates of each layer $l$, for 40 unseen Hamiltonians and 20 equally spaced times from $t=0$ to $5$. The dashed line is the first-order Trotter reference with 10 layers; the triangles are the second-order Strang reference with 9 layers, padded by an identity layer.}
\label{fig:gates}
\end{figure}

We analyse the $L=10$ circuits generated for the disordered TFIM
with the N\'eel initial state. We first examine how the $XX$ rotations
are distributed across layers and then test how accurately polynomial
fits to the learned circuit parameters reproduce the fidelity of the
generated circuits.

\subsection{Trotter-like structure of the $XX$ rotations}

To test how the learned $XX$ rotation angle $a_{l,j}$ on bond $(j,j+1)$
in layer $l$ depends on the time-scaled coupling $\gamma_j t$, we fit
$a_{l,j}=s_l\gamma_j t+c_l$ separately for each layer.
Each fit uses all active bonds in that layer for 40 unseen
Hamiltonians at 20 equally spaced times from $t=0$ to $5$.
Figure~\ref{fig:gates} plots $-s_l$ alongside the first-order
Trotter and second-order Strang reference values.

The first-order Trotter circuit consists of five even--odd steps of
duration $t/5$, giving $s_l=-1/5$ in every layer. For the Strang
circuit, let $A=-iH_{\mathrm{even}}$ and $B=-iH_{\mathrm{odd}}$,
with each on-site field split equally between its two adjacent bonds.
Each symmetric step takes the form
$S_2(\delta)=e^{\delta A/2}e^{\delta B}e^{\delta A/2}$.
Four such steps with $\delta=t/4$ give nine active layers after
adjacent half steps are merged. The two outer active layers therefore
have $s_l=-1/8$, while the seven interior layers have $s_l=-1/4$.
An identity layer completes the ten-layer reference circuit.

In the six middle layers of the generated circuit ($l=2,\ldots,7$),
the fitted slopes average about $-0.216$, closer to the first-order
Trotter value of $-0.2$ than to the Strang value of $-0.25$.
In the first and last layers, the slopes are smaller in magnitude,
especially in the first layer. This trend resembles the reduction
in slope magnitude in the first and last active layers of the Strang
circuit. Overall, the learned $XX$ rotations have a first-order
Trotter-like scale in the bulk, with a layer-dependent suppression
near the two ends of the circuit.

\begin{figure}[htbp]
\centering
\includegraphics[width=3.4in]{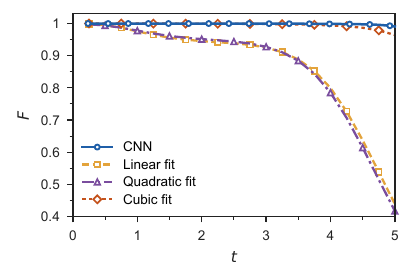}
\caption{\textbf{Effect of polynomial order on circuit fidelity.}
Mean state fidelity $F(t)$ over 20 unseen disordered TFIM Hamiltonians for
$N=12$, the N\'eel initial state, and circuits with $L=10$ layers.
The blue curve uses the parameters predicted by the neural generator.
The other three curves use polynomial fits to those parameters obtained
from 60 separate Hamiltonians. The linear fit uses only $\gamma_j t$,
$h_j t$, and $h_{j+1}t$. The quadratic and cubic fits include all terms
up to the indicated degree in the seven local inputs of Eq.~\eqref{eq:polyfit}.}
\label{fig:tfim_polynomial_fidelity}
\end{figure}

\subsection{Reconstructing the circuit from polynomial fits}

The layer-resolved slopes show that the leading $XX$ rotations
have a Trotter-like dependence on the bond coupling. To test how much
of the state fidelity this linear description captures, we reconstruct
the circuit using polynomial fits to the learned parameters.
For a gate on bond $(j,j+1)$ in layer $l$, we fit each of its 15
parameters $\theta_{l,p}$ to a polynomial of the local inputs
$\bm u=t\,(\gamma_j,\gamma_{j-1},\gamma_{j+1},
h_j,h_{j+1},h_{j-1},h_{j+2})$,
\begin{equation}
\begin{aligned}
\theta_{l,p}(\bm u) \simeq {}&
c^{(0)}_{l,p}
+\sum_k c^{(1)}_{l,p,k}u_k
+\sum_{k\le k'} c^{(2)}_{l,p,kk'}u_k u_{k'} \\
&+\sum_{k\le k'\le k''}
c^{(3)}_{l,p,kk'k''}u_k u_{k'}u_{k''}.
\end{aligned}
\label{eq:polyfit}
\end{equation}
Here $c^{(0)}_{l,p}$ is the constant term, and the
superscripts $(1)$, $(2)$ and $(3)$ denote the coefficients of the
linear, quadratic and cubic terms, respectively. For each layer $l$
and angle $p$, we determine one set of coefficients shared across
all active bonds by least-squares fitting to the angles predicted
by the neural generator for 60 unseen Hamiltonians. We then use
the fitted angles in all ten layers and evaluate the resulting
state fidelity on 20 additional Hamiltonians. 

Figure~\ref{fig:tfim_polynomial_fidelity} compares the mean
state fidelity of the generated circuits with that of circuits
reconstructed from polynomial fits to their circuit parameters. When the
angles are fitted using only linear terms in $\gamma_jt$, $h_jt$ and
$h_{j+1}t$, the mean fidelity falls to $0.439$ at $t=5$. The
quadratic fit includes all seven local inputs and their pairwise
products, yet its fidelity curve closely follows the linear-fit curve
and shows no improvement at $t=5$. Including cubic terms brings the
reconstructed circuit much closer to the neural generator, with a
mean fidelity of $0.964$ at $t=5$ compared with $0.991$ for the
generated circuit. The cubic terms that contribute to the learned rotations
have a characteristic dependence on the couplings and fields.
Examples include $\gamma_j h_j^2t^3$ in the $XX$ angle,
$\gamma_j^2h_jt^3$ in a $Z$ angle, and $\gamma_jh_jh_{j+1}t^3$
in the $YY$ angle. To interpret these mixed terms, consider a symmetric Strang
step of duration $\delta$,
\begin{equation}
S_2(\delta)
= e^{\delta A/2}\,e^{\delta B}\,e^{\delta A/2},
\end{equation}
where $A=-iH_{\mathrm{even}}$ and $B=-iH_{\mathrm{odd}}$
generate the evolution on the even and odd bonds, respectively.
The Baker--Campbell--Hausdorff (BCH) expansion gives
\begin{equation}
S_2(\delta)
=\exp\!\left[
\delta(A+B)
+\delta^3\!\left(
\frac{1}{12}[B,[B,A]]
-\frac{1}{24}[A,[A,B]]
\right)
+O(\delta^5)
\right].
\end{equation}
For a bond $(j,j+1)$, the relevant local contributions
to these nested commutators include
\begin{equation}
\begin{aligned}
[Z_j,[Z_j,X_jX_{j+1}]] &= 4X_jX_{j+1}, \\
[X_jX_{j+1},[X_jX_{j+1},Z_j]] &= 4Z_j, \\
[Z_{j+1},[Z_j,X_jX_{j+1}]] &= -4Y_jY_{j+1}.
\end{aligned}
\end{equation}
The first two commutators reproduce the $XX$ and $Z$
operators and give the
dependences $\gamma_jh_j^2$ and $\gamma_j^2h_j$, respectively.
The third produces a $YY$ operator involving the fields on both
sites of the bond, giving the dependence $\gamma_jh_jh_{j+1}$
observed in the learned $YY$ angle. The neural generator thus learns higher order corrections to the Trotter-like rotations whose mixed cubic terms have the operator structure and
coupling dependence expected from the leading BCH error of the Strang
step.

%=====================================================================
\section{Disordered XYZ chain with random tilted product states}
\label{sec:xyz_rot}

\begin{figure*}[t]
\centering
\includegraphics[width=0.88\textwidth]{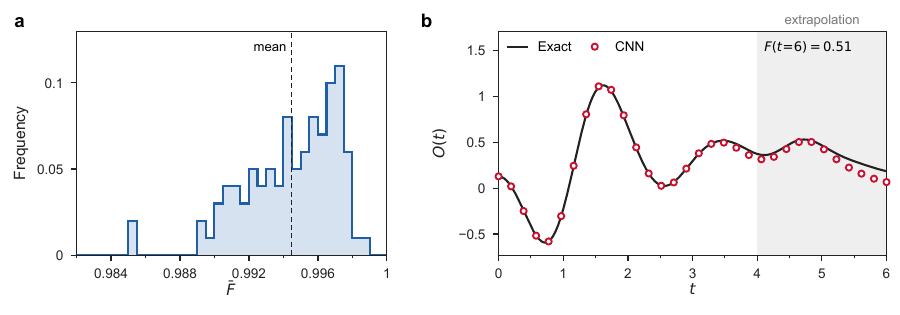}
\caption{\textbf{Disordered XYZ chain with random tilted product states.} Disordered XYZ chain, $N=12$, $L=20$, network trained on $t\in[0,4]$ with initial states $\bigotimes_jR_y(\alpha_j)|0\rangle$, $\alpha_j\sim U[-\pi,\pi)$. (a) Distribution of the time-averaged fidelity $\bar F$ over 32 held-out times in $[0,4]$ for 100 unseen pairs of Hamiltonian and initial state. The dashed line marks the mean. (b) Total magnetization $O(t)=\sum_j\langle Z_j\rangle(t)$ for the unseen pair whose $\bar F$ is closest to the mean. The shaded region lies beyond the training window $t_{\max}=4$.}
\label{fig:xyz_rot}
\end{figure*}

% Previous XYZ wording:
For the disordered XYZ chain, we train a CNN with the architecture used in the main text on random tilted product states. The four input rows are $J^x_jt$, $J^y_jt$, $J^z_jt$ and $\alpha_j$. The couplings are sampled independently from $U[-1,1]$. The time-averaged fidelities of the 100 unseen Hamiltonian--initial-state pairs in Fig.~\ref{fig:xyz_rot}(a) remain close to unity, comparable to the results for the N\'eel state. Near the end of the training window, the mean fidelity is about $0.97$. For the representative pair in Fig.~\ref{fig:xyz_rot}(b), the predicted magnetization closely follows the exact curve throughout the training window $t\in[0,4]$.
This agreement extends to $t\approx5$, with an absolute magnetization error below about $0.05$, before larger deviations appear.

%=====================================================================
\section{Ground-state preparation by imaginary-time evolution}
\label{sec:ground_preparation}

\begin{figure*}[t]
\centering
\includegraphics[width=0.88\textwidth]{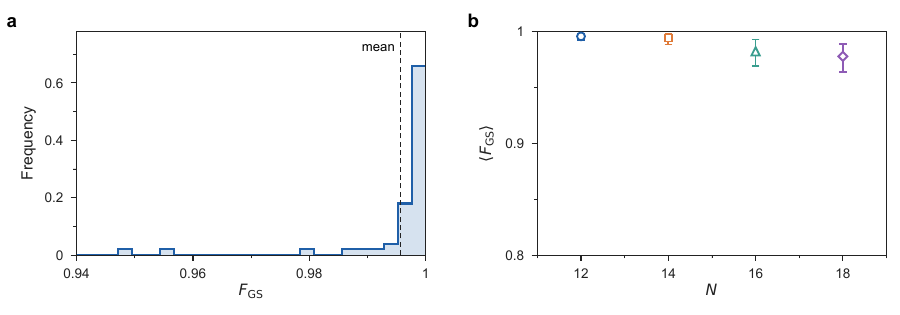}
\caption{\textbf{Ground-state preparation and transfer to larger systems.} Disordered TFIM with $N=12$, $\gamma_j\sim U[-0.5,0.5]$ and $h_j\sim U[0,1]$, starting from $|0\rangle^{\otimes N}$ and using a circuit with $L=6$ layers. (a) Distribution of the ground-state fidelity $F_{\mathrm{GS}}=|\langle\psi_{\mathrm{GS}}|\psi_{\text{}{\bm\theta}}(\tau=20)\rangle|^2$ for 50 unseen Hamiltonians. The dashed line marks the mean. (b) Mean ground-state fidelity after transferring the pretrained neural generator to larger chains, with 50 Hamiltonians at each size. Error bars denote 95\% confidence intervals of the mean. }
\label{fig:ground_preparation}
\end{figure*}

In imaginary-time evolution, excited-state components are exponentially suppressed relative to the ground state as $\tau$ increases. For an initial state $|\psi_0\rangle$ that lies in the same symmetry sector as the ground state and has nonzero overlap with it, the normalized state therefore satisfies
\begin{equation}
|\psi(\tau)\rangle
=
\frac{e^{-\tau H}|\psi_0\rangle}
{\sqrt{\langle\psi_0|e^{-2\tau H}|\psi_0\rangle}}
\xrightarrow{\tau\to\infty}
|\psi_{\mathrm{GS}}\rangle,
\end{equation}
up to an overall phase, assuming a nondegenerate ground state.

Here we show that the neural generator can prepare ground states through imaginary-time evolution of the disordered TFIM. We start from the ferromagnetic product state $|0\rangle^{\otimes N}$ and use a circuit with $L=6$ layers of two-qubit gates. The network is trained on normalized imaginary-time states only at the final time $\tau=20$. For every test Hamiltonian, we first verify that its global ground state belongs to the same parity sector as the initial state. We then quantify ground-state preparation at the final time by the fidelity
\begin{equation}
F_{\mathrm{GS}}
=
\left|\langle\psi_{\mathrm{GS}}|
\psi_{\text{}{\bm\theta}}(\tau=20)\rangle\right|^2,
\end{equation}
where $|\psi_{\mathrm{GS}}\rangle$ is the exact ground state and $|\psi_{\text{}{\bm\theta}}(\tau=20)\rangle$ is the state prepared by the generated circuit. For most test Hamiltonians in Fig.~\ref{fig:ground_preparation}(a), the ground-state fidelity is close to unity; lower values occur for a smaller subset. The mean fidelity is about $0.996$. We then apply the pretrained neural generator to larger chains without retraining. In Fig.~\ref{fig:ground_preparation}(b), the mean fidelity decreases with system size and the variation across Hamiltonians increases, while the mean remains close to $0.98$ at the largest tested size. These results demonstrate ground-state preparation on larger systems using the same trained network and a fixed circuit depth.

%=====================================================================
\section{Settings and network size}
\label{sec:model}

We implement the neural generator with a CNN. All networks share the architecture described in the Methods of the main text, namely $D=3$ circular one-dimensional convolutions with kernel size $K=5$, $C=64$ channels and GELU activations, followed by a $1\times1$ output convolution. Only the number of input rows, the circuit depth and the training protocol change between models. Table~\ref{tab:settings} lists the settings of every network used in the main text and in this Supplemental Material. In all runs the optimizer is Adam, the learning rate decays exponentially from $\mathrm{lr}_0$ to $10^{-4}$ over the listed number of epochs.

\begin{table*}[ht]
\centering
\caption{Settings of the trained networks. $M$ is the total number of training samples, $T$ the number of training times in $[0,t_{\max}]$, $B$ the number of samples per optimization step, Rows the number of input rows per site and Params the number of trainable network parameters. All networks use $D=3$, $K=5$ and $C=64$.}
\label{tab:settings}
\setlength{\tabcolsep}{2pt}
\begin{tabular}{lcccccccccc}
\toprule
Network & $L$ & Initial state & Rows & $M$ & $T$ & $t_{\max}$ & $B$ & Epochs & $\mathrm{lr}_0$ & Params \\
\midrule
\shortstack[l]{Disordered TFIM,\\random tilted product states} & 10 & $\bigotimes_jR_y(\alpha_j)|0\rangle$ & 3 & 9600 & 15 & 5 & 240 & 400 & $5\times10^{-4}$ & 51\,862 \\
\addlinespace[2pt]
\shortstack[l]{Disordered TFIM,\\N\'eel} & 10 & N\'eel & 3 & 6400 & 15 & 5 & 160 & 300 & $5\times10^{-4}$ &  51\,862 \\
\addlinespace[2pt]
\shortstack[l]{Disordered TFIM,\\N\'eel, $L=6$} & 6 & N\'eel & 3 & 6400 & 15 & 5 & 160 & 300 & $5\times10^{-4}$ & 47\,962 \\
\addlinespace[2pt]
\shortstack[l]{Disordered TFIM,\\N\'eel, parameter loss} & 10 & N\'eel & 3 & 6400 & 15 & 5 & 160 & 300 & $5\times10^{-4}$ & 51\,862 \\
\addlinespace[2pt]
Disordered XYZ & 20 & N\'eel & 4 & 9600 & 12 & 4 & 120 & 500 & $5\times10^{-4}$ & 61\,932 \\
\addlinespace[2pt]
\shortstack[l]{Disordered XYZ,\\random tilted product states} & 20 & $\bigotimes_jR_y(\alpha_j)|0\rangle$ & 4 & 12000 & 12 & 4 & 120 & 500 & $5\times10^{-4}$ & 61\,932 \\
\addlinespace[2pt]
\shortstack[l]{Disordered TFIM,\\imaginary time} & 18 & N\'eel & 3 & 12800 & 12 & 4 & 80 & 1200 & $7\times10^{-4}$ & 59\,662 \\
\addlinespace[2pt]
\shortstack[l]{Disordered TFIM,\\ground-state preparation} & 6 & $|0\rangle^{\otimes N}$ & 3 & 6400 & 1 & 20 & 80 & 300 & $7\times10^{-4}$ & 47\,962 \\
\bottomrule
\end{tabular}
\end{table*}

For $r$ input rows and $L$ circuit layers the number of weights is
\begin{equation}
n_{\rm params}=\underbrace{64(5r+1)+2\times64(5\times64+1)}_{\text{convolutions}}+\underbrace{15L\,(64+1)}_{\text{output layer}}.
\end{equation}
For real-time evolution of the disordered TFIM with $L=10$ ($r=3$), this gives $51\,862$ parameters; for the disordered XYZ chain with $L=20$ ($r=4$), it gives $61\,932$. The parameter count is independent of the system size $N$.

\bibliography{reference}